\documentclass[10pt]{article}
\usepackage{graphicx}
\usepackage{fullpage}
\usepackage{xcolor}
\usepackage{amsmath}
\usepackage{amsthm}
\usepackage{amssymb}
\usepackage{amsthm}

\newcommand{\ints}{\mathbb{Z}}
\newtheorem{theorem}{Theorem}
\newtheorem{lemma}[theorem]{Lemma}
\newtheorem{observation}[theorem]{Observation}

\title{An Obstruction-Free Implementation of test-and-set from Registers with Constant Solo Step Complexity}
\author{Dan Alistarh\\ Institute of Science and Technology Austria (ISTA) \\ 
d.alistarh@gmail.com
\and
Faith Ellen\\ Department of Computer Science, University of Toronto\\ 
faith@cs.toronto.edu}

\date{November 30, 2026}

\begin{document}

\maketitle

\begin{abstract}
Determining the expected step complexity of Leader Election and test-and-set from read/write registers against a strong adversary is one of the few major open problems in the theory of asynchronous shared memory.
All known lower bounds on the step complexity of these problems
assume bounded contention and are proved by bounding the length of solo executions.
They extend to randomized algorithms because they hold for every outcome of the coin flips:
some process takes many steps when it runs alone from the initial configuration.
Hence, these bounds hold with probability 1, even against an oblivious adversary.

We show that, without restricting contention, no lower bound on the length of solo executions of obstruction-free algorithms can be super-constant, even for solo executions that start from configurations reached by contended executions.
Specifically,
we give a deterministic obstruction-free Leader Election algorithm from registers in which a process running alone from any reachable configuration terminates within a constant number of steps.
The algorithm is a multi-level variant of Lamport's splitter, 
where two single-bit gates per level coordinate the process that stops at a splitter with the processes that move on to the next level.
Our result shows that the contention assumptions in previous lower bounds are necessary, and that any super-constant lower bound for randomized algorithms against a strong adversary must exploit contended executions, not only solo 
executions.
\end{abstract}

\section{Introduction}

In the \emph{Leader Election} problem, each participating process must output either {\sc win} or {\sc lose}, so that at most one process wins and, if all participants terminate, exactly one of them wins.
Closely related is the problem of implementing a \emph{test-and-set} object: any Leader Election algorithm can be turned into a linearizable test-and-set implementation using one additional binary register and at most two additional steps per process~\cite{Alistarh2010FastRandomized}.
We consider both problems in the standard asynchronous shared-memory model, in which $N$ processes communicate by reading and writing atomic registers, and an adversary controls how their steps are interleaved~\cite{Lyn96,AW98}.

Since test-and-set has consensus number two~\cite{Herlihy1991}, Leader Election has no deterministic wait-free solution from registers.
There are 
standard ways to circumvent this impossibility.
\emph{Randomized wait-free} algorithms must terminate with probability 1, and their cost is the expected number of steps a process takes against a \emph{strong} (adaptive) adversary.
A weaker, \emph{oblivious} adversary must 
fix the schedule in advance, independently of the outcomes of the processes' coin flips.

\emph{Obstruction-free} algorithms~\cite{HLM03} need only terminate when a process runs alone, and their cost is the \emph{solo step complexity}: the maximum number of steps a process takes, running alone from any reachable configuration, before it outputs.
The best previous
algorithms 
for these problems
have logarithmic cost.
Whether logarithmic cost is necessary is one of the few major open problems that remain in the theory of asynchronous shared memory~\cite{GW,AEF25}.

\paragraph{The obstruction-free route to lower bounds.}
Proving lower bounds directly against randomized algorithms is notoriously difficult,
as illustrated by Attiya and Censor-Hillel's $\Omega(N)$ lower bound on the expected step complexity of consensus~\cite{AC10} from registers.
For space complexity, there is a standard way around this difficulty:
prove the bound under a weaker progress condition, \emph{nondeterministic solo termination}~\cite{FHS98}: from every reachable configuration, a process running alone must have \emph{some} terminating execution.
This class contains both deterministic obstruction-free algorithms and randomized wait-free 
algorithms.
Since the number of registers used is a property of the algorithm, rather than of any particular execution, a space lower bound for this class immediately applies to randomized wait-free algorithms.
Fich, Herlihy, and Shavit introduced this approach to prove an $\Omega(\sqrt{N})$ space lower bound
on the number of registers needed
for randomized wait-free consensus~\cite{FHS98}.
The same approach underlies Zhu's 
$N-1$ space lower bound for randomized wait-free consensus~\cite{Zhu16}
and the $\Omega(\log N)$ space lower bound for 
randomized wait-free test-and-set 
by Giakkoupis and Woelfel~\cite{GiakkoupisWoelfel2012}.
Ellen, Gelashvili, and Zhu~\cite{revisionist}
proved that any lower bound on the number of registers used by obstruction-free algorithms to solve a task also applies to algorithms satisfying nondeterministic solo termination
and, hence, to randomized wait-free algorithms.
Then they used revisionist simulations to obtain 
lower bounds for a number of tasks, including a tight $N$ space lower bound for
obstruction-free and, hence, randomized wait-free consensus.
 
For step complexity, this requires additional care.
A lower bound showing that a nondeterministic solo-terminating algorithm has some long execution does not, by itself, imply a lower bound on the expected step complexity of a randomized algorithm, since the outcomes of the coin flips that produce this execution may occur with arbitrarily small probability.

The known step complexity lower bounds for Leader Election take 
a similar
route: they bound the 
length of some solo execution from the initial configuration.
There is a lower bound of $\Omega((\log N )/ \log \kappa)$,
where $\kappa$ is the \emph{write contention}: the maximum number of processes that can be simultaneously poised to write to the same register~\cite{ae14,alistarh2022lowerboundssharedmemoryleader}.
Recently,
a lower bound of
$\Omega((\log N) / (\log\log N + \log Q))$
was obtained,
where $Q \le \kappa$ is the \emph{value contention}: the maximum number of \emph{different} values that processes can be simultaneously poised to write to the same register~\cite{AEF25}.
For instance, 
this
bound is $\Omega((\log N)/\log\log N)$ whenever registers have $O(\log\log N)$ bits.
Both bounds also hold for \emph{weak} Leader Election~\cite{Alistarh2021Bounded}, which only requires that at most one process wins and that a process wins if it runs alone from the initial configuration.

These lower bounds also apply to randomized algorithms, for the following reason.
Their proofs construct executions in which the participating processes never see one another, so each of them behaves exactly as in its solo execution from the initial configuration.
Consequently, the arguments apply to every fixed combination of outcomes of the processes' coin flips.
In particular, they apply when the coin flips of each process are fixed so that its solo execution from the initial configuration is as short as possible.
The constructions yield
a process all of whose solo executions from the initial configuration are long.
An oblivious adversary can let this process run alone from the initial configuration, and then it takes that many steps with probability~1.
This argument was given for the write contention bound in the revised version of the paper by Alistarh, Gelashvili, and Nadiradze~\cite{alistarh2022lowerboundssharedmemoryleader}.\footnote{The conference version~\cite{Alistarh2021Bounded} used a separate argument to bound the expected length of solo executions of randomized algorithms, which gave a weaker bound. Since solo executions do not depend on the schedule, that bound also holds against an oblivious adversary.}
The same reasoning applies to the value contention bound~\cite{AEF25}, since its proof also only constructs executions that no participating process can distinguish from its solo execution from the initial configuration.
Hence, the lower bound on expected step complexity that is stated in~\cite{AEF25} for an adaptive adversary holds with probability~1, even against an oblivious adversary.
In other words, these are lower bounds on the cost of executions without contention.
They do not use the additional power of a strong adversary.

Both bounds are restricted: they become trivial when polynomially many processes can be simultaneously poised to write different values to the same register.
For randomized algorithms, these restrictions cannot be removed from lower bounds on the length of solo executions from the initial configuration.
This is because 
there are
adaptive algorithms ~\cite{Alistarh2010FastRandomized,GiakkoupisWoelfel2012}
where
a process that runs alone from the initial configuration takes only a constant expected number of steps.
As observed in~\cite{AEF25}, such algorithms must therefore have value contention $N^{\Omega(1)}$.
For deterministic obstruction-free algorithms, however, it has remained open whether these restrictions are artifacts of the proof techniques, that is, whether logarithmic solo step complexity is necessary~\cite{AEF25}.
Since solo step complexity is measured from every reachable configuration, a lower bound on it could first use contention to drive the algorithm into a configuration of its choice and only then let a process run alone.

\paragraph{Our contribution.}
We show that logarithmic solo step complexity is not necessary.
We present a deterministic obstruction-free Leader Election algorithm from registers with \emph{constant} solo step complexity.
From any reachable configuration, a process that runs alone 
terminates
within at most three iterations of the algorithm's main loop, and each iteration consists of at most seven reads and writes (Lemma~\ref{lem:OF}).
From the initial configuration, a solo execution terminates within one iteration.
By the transformation of~\cite{Alistarh2010FastRandomized}, 
there is also a linearizable deterministic obstruction-free 
implementation of test-and-set with \emph{constant} solo step complexity.

This result has two consequences.
First, the restrictions in the lower bounds of~\cite{ae14,alistarh2022lowerboundssharedmemoryleader, AEF25} are necessary,
even for deterministic obstruction-free algorithms.
Our algorithm has write contention and value contention $N$: its only multi-valued registers 
store process identifiers and all $N$ processes may be poised to write their identifiers to the same 
register.
By~\cite{AEF25}, this is unavoidable: constant solo step complexity is only possible if, for some constant $c > 0$, $N^c$ processes can be simultaneously poised to write different values to the same register.
Our algorithm shows that, 
once this is allowed, 
constant solo step complexity is indeed achievable.

Second, no lower bound on solo step complexity that holds for all obstruction-free algorithms and, hence, none that holds for all nondeterministic solo-terminating algorithms, can be super-constant for Leader Election or test-and-set, even if the solo executions start from configurations reached by highly contended executions.
Hence, the route that yielded the space lower bounds~\cite{FHS98,Zhu16,revisionist,GiakkoupisWoelfel2012} cannot yield super-constant lower bounds on the step complexity of Leader Election without restricting contention.
If a super-constant lower bound holds for randomized Leader Election against a strong adversary,
its proof must use the fact that a randomized algorithm has to terminate with probability 1
under \emph{every} schedule, including highly contended ones, and not only
under solo schedules.
If the bound is close to logarithmic, its proof must also use the adaptivity of the adversary, since $O(\log^* k)$ expected step complexity is achievable against an oblivious adversary~\cite{GiakkoupisWoelfel2012}.

Our result says nothing directly about randomized Leader Election against a strong adversary.
It is not clear whether randomization can resolve the contended executions of our algorithm efficiently, giving $o(\log N)$ expected step complexity against a strong adversary, or whether a super-constant lower bound holds in that setting.

\begin{table}[htb]
\begin{center}
\begin{tabular}{l|l|l}
Bound on solo step complexity & Reference & Comment \\ \hline\hline
$O(\log N)$ & \cite{AGTV} & tournament tree; single-bit registers suffice~\cite{AEF25} \\
$O(\log N)$ & \cite{TestAndSetInOptimalSpace} & $\Theta(\log N)$ registers \\ \hline
$\Omega\left(\frac{\log N}{\log \kappa}\right)$ & \cite{ae14,alistarh2022lowerboundssharedmemoryleader} & $\kappa$ is the write contention \\
$\Omega\left(\frac{\log N}{\log\log N + \log Q}\right)$ & \cite{AEF25} & $Q$ is the value contention \\ \hline
$O(1)$ & \textbf{This paper} & $\kappa = Q = N$ \\
\end{tabular}
\end{center}
\caption{Bounds on the solo step complexity of obstruction-free Leader Election for $N$ processes.
The lower bounds also hold for weak Leader Election and, with probability~1, for randomized algorithms against an oblivious adversary.}
\label{table:bounds}
\end{table}

\subsection{Related Work}

\paragraph{Upper bounds.}

Tromp and Vit\'anyi~\cite{twoProcessLeaderElection2002} gave a randomized two-process Leader Election algorithm with constant expected step complexity.
Afek, Gafni, Tromp, and Vit\'anyi~\cite{AGTV} extended it to $N$ processes by placing two-process instances at the nodes of a tournament tree~\cite{PF}.
Each process starts at a leaf and competes at each node on its path to the root, returning {\sc lose} as soon as it loses at some node.
This gives $O(\log N)$ expected step complexity against a strong adversary, which is still the best known bound in this setting.
Fixing the outcomes of the coin flips in the tournament tree gives a deterministic obstruction-free algorithm, because, from every reachable configuration, every solo execution of the two-process algorithm terminates within a constant number of steps, regardless of these outcomes.

In the RatRace algorithm of Alistarh, Attiya, Gilbert, Giurgiu, and Guerraoui~\cite{Alistarh2010FastRandomized},
processes descend a tree of randomized splitters and then compete in a tournament on the way back to the root.
When $k$ process participate, it has $O(\log k)$ expected step complexity.
Giakkoupis and Woelfel reduced its space usage~\cite{GiakkoupisWoelfel2012}.

Against an oblivious adversary, much faster algorithms are known, with $O(\log\log N)$~\cite{TestAndSetWeakAdversary2011} and $O(\log^* k)$~\cite{GiakkoupisWoelfel2012} expected step complexity.
Golab, Hendler, and Woelfel~\cite{Golab2006ConstantLeaderElection} solved Leader Election with $O(1)$ remote memory references, but their algorithm is not obstruction-free, since a process may wait indefinitely for another process to change the value of a register.

For deterministic obstruction-free algorithms, the focus has been on space.
Giakkoupis, Helmi, Higham, and Woelfel gave algorithms that use $O(\sqrt{N})$ registers~\cite{GHHW} and then $\Theta(\log N)$ registers~\cite{TestAndSetInOptimalSpace}.
The latter matches the $\Omega(\log N)$ space lower bound~\cite{StyerPeterson1989,GiakkoupisWoelfel2012} and has
$O(\log N)$
solo step complexity.

\paragraph{Lower bounds.}
The solo step complexity lower bounds for Leader Election build on the technique of Anderson and Kim~\cite{AndersonKim2002MutualExclusion}, who proved an $\Omega(\log N/\log\log N)$ lower bound on the time complexity of mutual exclusion.
Their argument inductively constructs an execution in which the active processes do not learn about one another.
When contention is low, they use a graph-theoretic argument to find a large set of non-conflicting processes and advance them by one step.
When contention is high, they let some processes complete, so that their writes overwrite the contended registers.

This technique was adapted to Leader Election by
Attiya, Fich, and Kaplan~\cite{AFK04}, who proved 
a lower bound of
$\Omega((\log N) / (\log\log N + \log \kappa))$,
which was improved to $\Omega((\log N )/ \log \kappa)$
by Attiya and Ellen~\cite[Section 8.3]{ae14}.
Independently,
Alistarh, Gelashvili, and Nadiradze~\cite{Alistarh2021Bounded}
obtained $\Omega((\log N)/\kappa)$ and $\Omega((\log N)/\kappa^2)$ bounds for deterministic and randomized algorithms, respectively.
An $\Omega((\log N)/\log\kappa)$ lower bound with
a simpler proof appears in a revised version of their paper~\cite{alistarh2022lowerboundssharedmemoryleader}, which extends it to randomized algorithms, with probability~1 against an oblivious adversary, using the argument described in the introduction.

Alistarh, Ellen, and Fedorov~\cite{AEF25} generalized the approach using \emph{faction graphs}, which compactly represent conflicts between groups of processes poised to write the same value, and obtained their value contention bound.
Since the tournament tree can be implemented with single-bit registers, their bound shows that $O(\log N)$ is 
almost optimal
for algorithms with polylogarithmic value contention.
Our algorithm complements 
this result: 
when value contention is 
at least polynomial,
the solo step complexity of obstruction-free Leader Election is constant.

Eghbali and Woelfel~\cite{Eghbali2018AbortableTestAndSet} proved an $\Omega(\log N/\log\log N)$ lower bound on the remote memory reference complexity of \emph{abortable} test-and-set.
Their argument handles high contention by aborting processes, which is not possible for standard Leader Election.

\section{Preliminaries}
We consider an asynchronous distributed system where a set, $P$, of
$N$ processes communicate through atomic read/write registers.
Each process, $p \in P$, has a distinct identifier, $id(p) \in \ints^+$.

A \emph{configuration} describes the state of each process and the value of each register.
In the initial configuration, each process is in its initial state and the value of each register
is 0.

An \emph{execution} is a sequence of steps of processes in the system, starting from 
some configuration. In each step, each process either reads a value from some register
or writes a value to some register. Then the process performs some amount of local
computation, which may cause it to change its state.
A process \emph{participates} in an execution if it performs at least one step in the execution.
A configuration, $C$, is \emph{reachable} if there is an execution starting from the initial configuration
that results in $C$.
An execution is \emph{solo} if only one process takes steps.

The \emph{step complexity} of an execution is the maximum number of steps performed by one process.
The \emph{step complexity} of an algorithm is the maximum step complexity of any 
execution of the algorithm starting from the initial configuration.
The \emph{solo step complexity} of an algorithm is the maximum number of steps in any solo
execution of the algorithm from a reachable configuration. 

In the \emph{Leader Election} problem, each process
that participates can output either {\sc win}
or {\sc lose}, indicating whether it won the election,
and then terminate.
In every execution of a Leader Election algorithm
from its initial configuration,\\
-\ at most one process outputs {\sc win} and,\\
-\ if all participating processes 
have terminated, then 
one of them has output
{\sc win}.

A Leader Election algorithm is \emph{obstruction free} 
if, for every process, $p \in P$, and from every reachable configuration, there is a solo execution (of the algorithm) by $p$ at the end of which $p$ has output.
In particular, if $p$ has already output in a configuration, then the empty execution from this configuration satisfies the requirement.

A \emph{test-and-set object} stores a single bit, which is initially 0. It supports one operation, \texttt{test-and-set},
which returns the value of the object and sets it to 1.
Thus, in a sequential execution, the first operation applied to a test-and-set object returns 0 and all subsequent operations return 0.

An implementation of a test-and-set object from registers
is a collection of registers, initial values for these registers, and an algorithm that processes perform in order to apply a test-and-set operation to the object.
An execution of the implementation is \emph{sequential}
if it starts from the initial configuration and each participating process 
performs a solo execution of \texttt{test-and-set} until it completes.
An implementation is linearizable if, for every execution, $E$, from its initial configuration, there is a sequential execution consisting of all completed test-and-test operations and a subset of the incomplete test-and-set operations in the execution such that:\\
-\ every complete operation in $E$ returns the same value in the sequential execution and,\\
-\ for every pair of operations $op$ and $op'$ in $E$ such that $op$ returns before $op'$ begins, if $op'$ is in the sequential execution, it occurs after $op$.

Any Leader Election algorithm can be deterministically converted into a linearizable implementation of a test-and-set object using a single binary register, which serves as a gate~\cite{Alistarh2010FastRandomized}. Initially,
the gate is 0. A process begins a test-and-set operation by reading the gate.
If the gate is 1, it simply outputs 1.
If the gate is 0, it writes 1 to the gate and proceeds with the Leader Election algorithm.
The process outputs 0 if it wins the Leader Election and outputs 1 if it loses the Leader Election.

A \emph{Splitter}~\cite{lamport1987fast,moir1995wait}
is an object
that supports one operation, \texttt{split}, which each process can call at most once.
This operation returns one of three different values:
{\sc stop}, {\sc left}, or {\sc right}.
In every execution,\\
\hspace*{.5in}-\ {\sc stop} is returned at most once,\\
\hspace*{.5in}-\ a call of \texttt{split} that starts after another call has returned does not return {\sc stop},\\
\hspace*{.5in}-\ if the first call of \texttt{split} returns before any other calls start, 
then it returns {\sc stop }, and\\
\hspace*{.5in}-\ if there is more than one call, then they do not all return the same value.\\
A simple wait-free implementation of a Splitter appears in
Figure~\ref{fig:split}. 
It uses a register, $X$, which must be large enough to hold the identifier of any process and a one-bit register, $Y$, which is initially 0.
and serves as a gate.
A process, $p$ begins by writing its identifier to $X$ and then reads $Y$.
If $Y =1$, then it simply outputs {\sc left}.
Otherwise, it writes 1 to $Y$ and reads $X$.
If $X$ still contains its identifier, then $p$ outputs {\sc stop}.
If $X$ contains the identifier of another process, then $p$ outputs {\sc right}.
Note that this implementation is not linearizable,
since a process can return {\sc right} only if it runs
concurrently with another process.
The worst-case step complexity of this algorithm is 4.

\begin{figure}[htb]
\begin{center}
\parbox[t]{2.5in}{
\begin{tabbing}
XXXX\=\kill
code for process $p$:\\[6pt]
1\ $X \leftarrow \texttt{write}(id(p))$\\
2\ if $\texttt{read}(Y) = 1$\\
3\ then return {\sc left}\\
4\ else $Y \leftarrow \texttt{write}(1)$\\
5\>if $\texttt{read}(X) = id(p)$\\
6\>then return {\sc stop}\\
7\>else return {\sc right}
\end{tabbing}}
\vspace*{-24pt}
\end{center}
\caption{A Splitter implementation}
\label{fig:split}
\end{figure}

The splitter first appeared in Lamport's fast mutual exclusion algorithm~\cite{lamport1987fast} and was formalized by Moir and Anderson~\cite{moir1995wait}, who used grids of splitters for wait-free renaming.
Networks of splitters, often randomized, have 
been used extensively in renaming, adaptive collect, and test-and-set algorithms, e.g.~\cite{Attiya2010AdaptiveCollect,Alistarh2010FastRandomized}.

\section{The Leader Election Algorithm}

Figure~\ref{fig:leader-elect} 
presents an obstruction-free Leader Election algorithm that uses only splitters and registers. Since a splitter has an implementation from registers, this algorithm
can easily be converted to one that only uses registers
by replacing line 3 with a slightly modified version of the code in Figure~\ref{fig:split}.

Our algorithm is a multi-level variant of Lamport's splitter~\cite{lamport1987fast,moir1995wait}.
A splitter returns {\sc stop} to at most one process, returns {\sc stop} to a process that runs alone, and never returns {\sc stop} to a process whose call starts after another call has completed.
Therefore, a single splitter 
elects a leader in the absence of contention. But under contention it may return {\sc stop} to no process at all.
The natural remedy is to send the processes that do not receive {\sc stop} to a fresh splitter at the next level.
This gives a sequence of levels $\ell = 1, 2, \ldots$, each with its own splitter $S_\ell$.
The difficulty is that a process which receives {\sc stop} at level $\ell$ cannot safely output {\sc win}, since processes that moved on to level $\ell+1$ might win there.
Conversely, the processes that moved on cannot tell whether some process stopped at level $\ell$.

We resolve this conflict with two single-bit registers per level, $G_\ell$ and $A_\ell$, which act as gates.
They
 are initially open (that is, have value $0$). 
A process that receives {\sc stop} from $S_\ell$ closes $G_\ell$ and then reads $A_\ell$.
If $A_\ell$ is still open, it outputs {\sc win}; otherwise, it proceeds to level $\ell+1$.
A process that receives {\sc left} or {\sc right} closes $A_\ell$ and then reads $G_\ell$.
If $G_\ell$ is closed, it outputs {\sc lose}; otherwise, it closes $G_\ell$ itself and proceeds to level $\ell+1$.
This is the write-then-read handshake familiar from mutual exclusion: if two processes each  
closes its
own gate and then 
reads the gate of the other process,
at least one of them 
sees a closed gate.
Hence, if a process wins at level $\ell$, every other process that reaches level $\ell$ loses there.
So no process ever reaches level $\ell+1$, and no other process wins.

Processes that move on from level $\ell$ also close $G_\ell$, so $G_\ell$ is closed as soon as any process has gone beyond level $\ell$ (Observation~\ref{obs:Gclosed}).
This is the key to constant solo step complexity.
Consider a process $p$ that runs alone from an arbitrary reachable configuration.
Let $\ell$ be the next level that $p$ starts.
If $G_\ell$ is already closed, then some other process has completed its call to $S_\ell$.
So $p$ does not receive {\sc stop}, finds $G_\ell$ closed, and loses.
Otherwise, no process has gone beyond level $\ell$.
If $p$ does not output at level $\ell$, it is the first process to reach level $\ell+1$, where it receives {\sc stop} from the untouched splitter $S_{\ell+1}$, finds $A_{\ell+1}$ open, and wins.

The algorithm is not wait-free; no deterministic algorithm can be.
For instance, two processes can be scheduled so that neither receives {\sc stop} at any level, and both move on forever.

\begin{figure}[htb]
\begin{center}
\parbox[t]{3in}{
\begin{tabbing}
XXXX\=\kill
code for process $p$:\\[6pt]
1\ $\ell \leftarrow 1$\\
2\ repeat\\
3\>$s \leftarrow $\texttt{split}($S_\ell$)\\
4\>if $s =$ {\sc stop}\\
5\>then \=$G_\ell \leftarrow \texttt{write}(1)$\\ 
6\>\>if $\texttt{read}(A_\ell) = 0$ then output {\sc win}\\
7\>else~~$A_\ell \leftarrow \texttt{write}(1)$\\
8\>\>if $\texttt{read}(G_\ell) = 1$ then output {\sc lose}\\
9\>\>$G_\ell \leftarrow \texttt{write}(1)$\\
10\>$\ell \leftarrow \ell + 1$
\end{tabbing}
}
\vspace*{-24pt}
\end{center}
\caption{An Implementation of Leader Election from Splitters and Registers}
\label{fig:leader-elect}
\end{figure}

We begin the proof of correctness with a simple observation.

\begin{observation}
In every reachable configuration, if some process has reached 
an iteration larger than $\ell$, then $G_\ell =1$.
\label{obs:Gclosed}
\end{observation}

\begin{proof}
If a process increments it local copy of $\ell$ on line 10,
then it has already written 1 to $G_\ell$ on line 5 or 9.
\end{proof}

Next, we prove that the outputs from each execution of the algorithm satisfy the two requirements.

\begin{lemma}
In every execution from the initial configuration,
at most one process outputs {\sc win}.
\label{lem:only1win}
\end{lemma}

\begin{proof}
Consider an arbitrary execution from the initial configuration.
Let $\ell$ be the lowest iteration in which there is a process,
$p$, that outputs {\sc win}.
In the step that it does so, it read $A_\ell = 0$ line 6.
In its previous step, $p$ wrote 1 to $G_\ell$ on line 5
and in its step before that, $p$ got response {\sc stop} from 
$\texttt{split}(S_\ell)$ on line 3.

To obtain a contradiction, suppose another process $q$ also outputs {\sc win} in some iteration $\ell' \geq \ell$.
From the specifications of a splitter, only one process
gets get response {\sc stop} from $\texttt{split}(S_\ell)$.
Thus $q$ did not perform line 6 in iteration $\ell$
and $\ell' > \ell$.
Prior to reaching iteration $\ell +1$, $q$ 
wrote 1 to $A_\ell$ on line 7.
This happens after $p$ read $A_\ell = 0$, which happens 
after $p$ wrote 1 to $G_\ell$.
Thus, when $q$ reads $G_\ell$ on line 8, it outputs {\sc lose}, so it does not
reach iteration $\ell'$. This is a contradiction.
\end{proof}

\begin{lemma}
If all participating processes have output, then exactly one of them outputs {\sc win}.
\end{lemma}

\begin{proof}
Consider any execution in which all participating processes output
{\sc win} or {\sc lose}.
Let $\ell$ be the largest iteration reached by any participating process.

To obtain a contradiction, suppose no process gets response
{\sc stop} from $\texttt{split}(S_\ell)$ on line 3.
Then no process writes 1 to $G_\ell$ on line 5
and all processes that reach iteration $\ell$ perform line 8.
However, the first process that 
does so reads $G_\ell = 0$ and reaches iteration $\ell+1$,
contradicting the definition of $\ell$.

Hence, some process gets response
{\sc stop} from $\texttt{split}(S_\ell)$ on line 3.
If it reads $A_\ell = 1$ on line 6, it reaches iteration $\ell+1$,
contradicting the definition of $\ell$.
Therefore, it reads $A_\ell = 0$
and outputs {\sc win}.
\end{proof}

Thus, Figure~\ref{fig:leader-elect} 
is a correct Leader Election algorithm.
Finally, we prove that this algorithm has constant solo step complexity and, hence, is obstruction-free.

\begin{lemma}
If $C$ is a reachable configuration in which process $p$ has not yet output, then, in its solo execution from $C$, $p$ outputs
{\sc win} or {\sc lose} and terminates within 3 iterations of the loop.
\label{lem:OF}
\end{lemma}

\begin{proof}
Let $C$ be a reachable configuration and let $p$ be a process that has not
output in the execution from the initial configuration to $C$.
In its solo execution from $C$, if $p$ does not terminate during its current iteration, it eventually 
starts a new iteration, $\ell$,
where it is poised to call $\texttt{split}(S_\ell)$ on line 3.

First suppose that $G_\ell = 1$ in configuration $C$.
From the code, the process that wrote 1 to $G_\ell$
has already completed a call to $\texttt{split}(S_\ell)$.
Hence, by the specification of a splitter, $p$ does not receive
{\sc stop} from its call to $\texttt{split}(S_\ell)$.
Then $p$ writes to $A_\ell$, reads $G_\ell$, 
outputs {\sc lose}, and terminates.

Otherwise, in configuration $C$,
$G_\ell = 0$ and,
by Observation \ref{obs:Gclosed}, no process has reached iteration $\ell + 1$.
If $p$ does not terminate during iteration $\ell$, it eventually
starts iteration $\ell + 1$.
In this iteration, 
$p$  receives {\sc stop} from its call to $\texttt{split}(S_{\ell+1})$,
writes 1 to $G_{\ell+1}$, reads $A_{\ell+1} = 0$, outputs
{\sc win}, and terminates.
\end{proof}

From the code, there is a small constant upper bound on the number of steps a process performs in any iteration.
Thus, it follows that the algorithm in Figure~\ref{fig:leader-elect}
has constant solo step complexity.

As in \cite{AFK04,Alistarh2021Bounded}, Leader Election among $N$ processes
can be solved using
a tournament tree with fan-in in $\kappa$ and an instance of our Leader Election algorithm (for $\kappa$ processes) at each internal
node.
It has write contention $\kappa$ and $O(\log_{\kappa} N) = O((\log N)/\log \kappa)$ solo step
complexity.
When $\kappa \in N^{O(1)}$, the solo step complexity is constant. However,
the implementation of test-and-set obtained from it (using a single binary register that serves as a gate) has write contention $N$.
This is because all processes can be simultaneously poised to write to this gate.

\section{Conclusion}

We have shown that Leader Election, and hence test-and-set, has a deterministic obstruction-free implementation from registers with constant solo step complexity, using a multi-level variant of Lamport's splitter.
Together with the lower bound of~\cite{AEF25}, this shows that the solo step complexity of obstruction-free Leader Election depends crucially on value contention.
Constant solo step complexity is achievable when value contention $N$ is allowed, as in our algorithm, but it is impossible unless value contention is $N^{\Omega(1)}$, and $\Omega(\log N/\log\log N)$ steps are necessary when value contention is polylogarithmic.
In particular, lower bounds on solo step complexity that hold for all obstruction-free, or all nondeterministic solo-terminating, algorithms cannot settle the step complexity of Leader Election.
The existing step complexity lower bounds only bound the cost of executions without contention, so they hold even against an oblivious adversary.
A super-constant lower bound on the expected step complexity of randomized Leader Election against a strong adversary must exploit contended executions.

\section*{Acknowledgements}
Faith Ellen was supported in part by the Natural Science and Engineering Research Council of Canada (NSERC) grant RGPIN-2026-07939.

\paragraph{Statement on the use of AI tools.}
D.A.\ used Anthropic's Claude Fable~5 for ideation, which led to a first, more complex version of the algorithm, and to check the initial proof of 
that algorithm. The current version of the algorithm  was obtained and written by F.E. Anthropic's Claude Opus~5.5 was used for copy-editing.

\bibliographystyle{plain}
\bibliography{biblio}

\begin{thebibliography}{10}

\bibitem{AGTV}
Yehuda Afek, Eli Gafni, John Tromp, and Paul M.~B. Vit\'{a}nyi.
\newblock Wait-free test-and-set (extended abstract).
\newblock In {\em Proceedings of the 6th International Workshop on Distributed
  Algorithms (WDAG)}, pages 85--94, 1992.

\bibitem{TestAndSetWeakAdversary2011}
Dan Alistarh and James Aspnes.
\newblock Sub-logarithmic test-and-set against a weak adversary.
\newblock In {\em Proceedings of the 25th International Symposium on
  Distributed Computing (DISC)}, volume 6950 of {\em Lecture Notes in Computer
  Science}, pages 97--109, 2011.

\bibitem{Alistarh2010FastRandomized}
Dan Alistarh, Hagit Attiya, Seth Gilbert, Andrei Giurgiu, and Rachid Guerraoui.
\newblock Fast randomized test-and-set and renaming.
\newblock In {\em Proceedings of the 24th international Symposium on
  Distributed Computing (DISC)}, volume 6343 of {\em Lecture Notes in Computer
  Science}, pages 94--108, 2010.

\bibitem{AEF25}
Dan Alistarh, Faith Ellen, and Alexander Fedorov.
\newblock An almost-logarithmic lower bound for leader election with bounded
  value contention.
\newblock In {\em Proceedings of the 39th International Symposium on
  Distributed Computing (DISC)}, volume 356 of {\em LIPIcs}, pages 3:1--3:16,
  2025.

\bibitem{Alistarh2021Bounded}
Dan Alistarh, Rati Gelashvili, and Giorgi Nadiradze.
\newblock Lower bounds for shared-memory leader election under bounded write
  contention.
\newblock In {\em Proceedings of the 35th International Symposium on
  Distributed Computing (DISC)}, volume 209 of {\em LIPIcs}, pages 4:1--4:17,
  2021.

\bibitem{alistarh2022lowerboundssharedmemoryleader}
Dan Alistarh, Rati Gelashvili, and Giorgi Nadiradze.
\newblock Lower bounds for shared-memory leader election under bounded write
  contention.
\newblock {\em ar{X}iv}, abs/2108.02802v3, 2022.

\bibitem{AndersonKim2002MutualExclusion}
James~H. Anderson and Yong{-}Jik Kim.
\newblock An improved lower bound for the time complexity of mutual exclusion.
\newblock {\em Distributed Computing}, 15(4):221--253, 2002.

\bibitem{AC10}
Hagit Attiya and Keren Censor{-}Hillel.
\newblock Lower bounds for randomized consensus under a weak adversary.
\newblock {\em {SIAM} J. Comput.}, 39(8):3885--3904, 2010.

\bibitem{ae14}
Hagit Attiya and Faith Ellen.
\newblock {\em Impossibility Results for Distributed Computing}.
\newblock Synthesis Lectures on Distributed Computing Theory. Morgan {\&}
  Claypool Publishers, 2014.

\bibitem{AFK04}
Hagit Attiya, Faith~Ellen Fich, and Yaniv Kaplan.
\newblock Lower bounds for adaptive collect and related objects.
\newblock In {\em Proceedings of the Twenty-Third Annual {ACM} Symposium on
  Principles of Distributed Computing ({PODC})}, pages 60--69, 2004.

\bibitem{Attiya2010AdaptiveCollect}
Hagit Attiya, Fabian Kuhn, C.~Greg Plaxton, Mirjam Wattenhofer, and Roger
  Wattenhofer.
\newblock Efficient adaptive collect using randomization.
\newblock {\em Distributed Computing}, 18(3):179--188, 2006.

\bibitem{AW98}
Hagit Attiya and Jennifer Welch.
\newblock {\em Distributed Computing. Fundamentals, Simulations, and Advanced
  Topics (second edition)}.
\newblock Wiley, 2004.

\bibitem{Eghbali2018AbortableTestAndSet}
Aryaz Eghbali and Philipp Woelfel.
\newblock An almost tight {RMR }lower bound for abortable test-and-set.
\newblock In {\em Proceedings of the 32nd International Symposium on
  Distributed Computing (DISC)}, volume 121 of {\em LIPIcs}, pages 21:1--21:19,
  2018.

\bibitem{revisionist}
Faith Ellen, Rati Gelashvili, and Leqi Zhu.
\newblock Revisionist simulations: A new approach to proving space lower
  bounds.
\newblock In {\em Proceedings of the 2018 ACM Symposium on Principles of
  Distributed Computing (PODC)}, pages 61--70, 2018.

\bibitem{FHS98}
Faith Fich, Maurice Herlihy, and Nir Shavit.
\newblock On the space complexity of randomized synchronization.
\newblock {\em Journal of the {ACM}}, 45(5):843--862, 1998.

\bibitem{GHHW}
George Giakkoupis, Maryam Helmi, Lisa Higham, and Philipp Woelfel.
\newblock An $o(\sqrt n)$ space bound for obstruction-free leader election.
\newblock In {\em Proceedings of the 27th International Symposium on
  Distributed Computing (DISC)}, volume 8205 of {\em Lecture Notes in Computer
  Science}, pages 46--60, 2013.

\bibitem{TestAndSetInOptimalSpace}
George Giakkoupis, Maryam Helmi, Lisa Higham, and Philipp Woelfel.
\newblock Test-and-set in optimal space.
\newblock In {\em Proceedings of the 47th Annual {ACM} Symposium on Theory of
  Computing (STOC)}, pages 615--623, 2015.

\bibitem{GiakkoupisWoelfel2012}
George Giakkoupis and Philipp Woelfel.
\newblock On the time and space complexity of randomized test-and-set.
\newblock In {\em Proceedings of the 31st Annual {ACM} Symposium on Principles
  of Distributed Computing (PODC)}, pages 19--28, 2012.

\bibitem{GW}
George Giakkoupis and Philipp Woelfel.
\newblock Efficient randomized test-and-set implementations.
\newblock {\em Distributed Computing}, 32(6):565--586, 2019.

\bibitem{Golab2006ConstantLeaderElection}
Wojciech Golab, Danny Hendler, and Philipp Woelfel.
\newblock An o(1) {RMR}s leader election algorithm.
\newblock In {\em Proceedings of the 25th Annual {ACM} Symposium on Principles
  of Distributed Computing (PODC)}, pages 238--247, 2006.

\bibitem{Herlihy1991}
Maurice Herlihy.
\newblock Wait-free synchronization.
\newblock {\em {ACM} Transactions on Programming Languages and Systems},
  13(1):124--149, 1991.

\bibitem{HLM03}
Maurice Herlihy, Victor Luchangco, and Mark Moir.
\newblock Obstruction-free synchronization: Double-ended queues as an example.
\newblock In {\em Proceedings of the 23rd International Conference on
  Distributed Computing Systems (ICDCS)}, pages 522--529, 2003.

\bibitem{lamport1987fast}
Leslie Lamport.
\newblock A fast mutual exclusion algorithm.
\newblock {\em {ACM} Transactions on Computer Systems (TOCS)}, 5(1):1--11,
  1987.

\bibitem{Lyn96}
Nancy~A. Lynch.
\newblock {\em Distributed Algorithms}.
\newblock Morgan Kaufmann, 1996.

\bibitem{moir1995wait}
Mark Moir and James~H Anderson.
\newblock Wait-free algorithms for fast, long-lived renaming.
\newblock {\em Science of Computer Programming}, 25(1):1--39, 1995.

\bibitem{PF}
Gary~L. Peterson and Michael~J. Fischer.
\newblock Economical solutions for the critical section problem in a
  distributed system (extended abstract).
\newblock In {\em Proceedings of the 9th Annual {ACM} Symposium on Theory of
  Computing (STOC)}, pages 91--97, 1977.

\bibitem{StyerPeterson1989}
Eugene Styer and Gary~L. Peterson.
\newblock Tight bounds for shared memory symmetric mutual exclusion problems.
\newblock In {\em Proceedings of the 8th Annual {ACM} Symposium on Principles
  of Distributed Computing (PODC)}, pages 177--191, 1989.

\bibitem{twoProcessLeaderElection2002}
John Tromp and Paul Vitányi.
\newblock Randomized two-process wait-free test-and-set.
\newblock {\em Distributed Computing}, 15(3):127--135, 2002.

\bibitem{Zhu16}
Leqi Zhu.
\newblock A tight space bound for consensus.
\newblock In {\em Proceedings of the 48th Annual {ACM} Symposium on Theory of
  Computing (STOC)}, pages 345--350, 2016.

\end{thebibliography}
\end{document}